\documentclass[conference]{IEEEtran}
\usepackage{cite}
\usepackage{amsmath,amssymb,amsfonts}
\usepackage{graphicx}
\usepackage{textcomp}
\usepackage{xcolor}
\usepackage{booktabs,multirow}
\usepackage{url}
\newcommand{\MaeMedian}{11.68}

\newcommand{\RtwoMedian}{\textminus{}0.05}
\newcommand{\MaeCov}{9.12}

\newcommand{\RtwoCov}{0.36}

\newcommand{\MaeHc}{9.04}

\newcommand{\RtwoHc}{0.29}
\newcommand{\MaeHcC}{8.04}

\newcommand{\RtwoHcC}{\textminus{}0.07}
\newcommand{\MaeTpl}{9.21}

\newcommand{\RtwoTpl}{0.29}
\newcommand{\MaeTplC}{7.77}

\newcommand{\RtwoTplC}{0.50}
\newcommand{\MaePpgs}{10.03}

\newcommand{\RtwoPpgs}{0.20}
\newcommand{\MaePpgsC}{8.66}

\newcommand{\RtwoPpgsC}{0.39}
\newcommand{\MaePpgp}{9.83}

\newcommand{\RtwoPpgp}{0.24}
\newcommand{\MaePpgpC}{8.81}

\newcommand{\RtwoPpgpC}{0.36}
\newcommand{\MaeRnd}{9.44}

\newcommand{\RtwoRnd}{0.27}
\newcommand{\MaeRndC}{8.42}

\newcommand{\RtwoRndC}{0.41}
\newcommand{\MaeChr}{8.92}

\newcommand{\RtwoChr}{0.32}
\newcommand{\MaeChrC}{7.88}

\newcommand{\RtwoChrC}{0.47}
\newcommand{\MaeMom}{8.51}

\newcommand{\RtwoMom}{0.36}
\newcommand{\MaeMomC}{7.51}

\newcommand{\RtwoMomC}{0.50}
\newcommand{\MaeMan}{8.71}

\newcommand{\RtwoMan}{0.34}
\newcommand{\MaeManC}{7.51}

\newcommand{\RtwoManC}{0.51}

\newcommand{\MaeFslC}{8.86}

\newcommand{\MaeFshC}{8.95}

\newcommand{\CADiff}{\textminus{}1.34}
\newcommand{\CALo}{\textminus{}2.11}
\newcommand{\CAHi}{\textminus{}0.59}
\newcommand{\CBaDiff}{+0.24}
\newcommand{\CBaLo}{\textminus{}0.31}
\newcommand{\CBaHi}{+0.83}
\newcommand{\CBbDiff}{+0.88}
\newcommand{\CBbLo}{+0.13}
\newcommand{\CBbHi}{+1.62}

\newcommand{\MomTplDiff}{\textminus{}0.27}
\newcommand{\MomTplLo}{\textminus{}0.91}
\newcommand{\MomTplHi}{+0.36}
\newcommand{\ManTplDiff}{\textminus{}0.27}
\newcommand{\ManTplLo}{\textminus{}0.85}
\newcommand{\ManTplHi}{+0.28}

\newcommand{\HcCovDiff}{\textminus{}1.08}
\newcommand{\HcCovLo}{\textminus{}1.84}
\newcommand{\HcCovHi}{\textminus{}0.28}

\newcommand{\PpgpTplDiff}{+1.03}
\newcommand{\PpgpTplLo}{+0.27}
\newcommand{\PpgpTplHi}{+1.77}
\newcommand{\MaeSbpCov}{8.55}
\newcommand{\SbpTplDiff}{+0.50}
\newcommand{\SbpTplLo}{+0.12}
\newcommand{\SbpTplHi}{+0.89}
\newcommand{\LkMaeCyc}{5.45}
\newcommand{\LkRtwoCyc}{0.65}
\newcommand{\LkRtwoSdCyc}{0.04}
\newcommand{\LkMaeSub}{9.09}
\newcommand{\LkRtwoSub}{0.17}
\newcommand{\LkRtwoSdSub}{0.13}
\newcommand{\LkShared}{96}
\newcommand{\LkAuthRtwo}{0.62}
\newcommand{\BcWorseMin}{2.5}
\newcommand{\BcWorseMax}{5.8}
\newcommand{\PdbN}{300}
\newcommand{\PdbPpgDiff}{+0.06}
\newcommand{\PdbPpgLo}{\textminus{}0.27}
\newcommand{\PdbPpgHi}{+0.37}

\newcommand{\PdbTplPpgDiff}{+0.12}
\newcommand{\PdbTplPpgLo}{\textminus{}0.61}
\newcommand{\PdbTplPpgHi}{+0.92}

\newcommand{\PdbRtwoCov}{0.10}

\newcommand{\AuPeriod}{152}
\newcommand{\AuHrK}{395}
\newcommand{\AuHrTwo}{79}
\newcommand{\SensPre}{0.02}
\newcommand{\SensAll}{0.17}
\newcommand{\HcWorst}{59}
\newcommand{\AgeMedian}{35}
\newcommand{\AgeMin}{20}
\newcommand{\AgeMax}{69}
\newcommand{\NCycles}{1{,}364}
\newcommand{\NParamM}{5.0}
\newcommand{\PtN}{1{,}000}
\newcommand{\PtWin}{35{,}363}
\newcommand{\PtPer}{40}
\newcommand{\PtSteps}{4{,}000}
\newcommand{\PtBatch}{256}
\newcommand{\FiveADiff}{\textminus{}0.87}
\newcommand{\FiveALo}{\textminus{}1.48}
\newcommand{\FiveAHi}{\textminus{}0.21}
\newcommand{\FiveBDiff}{\textminus{}0.55}
\newcommand{\FiveBLo}{\textminus{}1.89}
\newcommand{\FiveBHi}{+0.49}
\newcommand{\FiveCDiff}{+0.35}
\newcommand{\FiveCLo}{\textminus{}0.31}
\newcommand{\FiveCHi}{+1.05}

\newcommand{\FiveAsecDiff}{\textminus{}0.49}
\newcommand{\FiveAsecLo}{\textminus{}0.97}
\newcommand{\FiveAsecHi}{+0.02}
\newcommand{\FiveBsecDiff}{+0.49}
\newcommand{\FiveBsecLo}{+0.10}
\newcommand{\FiveBsecHi}{+0.87}

\newcommand{\FivePpgTplSecDiff}{\textminus{}0.33}
\newcommand{\FivePpgTplSecLo}{\textminus{}0.89}
\newcommand{\FivePpgTplSecHi}{+0.24}
\newcommand{\MaeFiveAbp}{8.12}
\newcommand{\RtwoFiveAbp}{0.31}
\newcommand{\MaeFiveAbpAlone}{8.90}
\newcommand{\RtwoFiveAbpAlone}{0.28}
\newcommand{\MaeFivePpgPre}{8.68}
\newcommand{\RtwoFivePpgPre}{\textminus{}2.14}
\newcommand{\MaeFivePpgPreAlone}{9.25}
\newcommand{\RtwoFivePpgPreAlone}{\textminus{}0.81}
\newcommand{\MaeFiveRndP}{8.99}
\newcommand{\RtwoFiveRndP}{0.28}
\newcommand{\MaeFiveRndPAlone}{9.75}
\newcommand{\RtwoFiveRndPAlone}{0.24}
\newcommand{\MaeFiveAbpOut}{7.93}
\newcommand{\RtwoFiveAbpOut}{0.47}
\newcommand{\MaeFiveAbpOutAlone}{9.07}
\newcommand{\RtwoFiveAbpOutAlone}{0.32}
\newcommand{\MaeFivePpgPreOut}{7.44}
\newcommand{\RtwoFivePpgPreOut}{0.53}
\newcommand{\MaeFivePpgPreOutAlone}{8.35}
\newcommand{\RtwoFivePpgPreOutAlone}{0.40}

\newcommand{\DiagWorst}{334}

\newcommand{\NMain}{223}
\newcommand{\NAll}{226}
\newcommand{\CAAbs}{1.3}
\newcommand{\DimMom}{1024}
\newcommand{\DimChr}{768}
\newcommand{\DimMan}{256}
\newcommand{\DimRes}{512}
\newcommand{\PtTrain}{900}
\newcommand{\PtHeld}{100}

\newcommand{\PtCropS}{8}
\newcommand{\LkRtwoCycMain}{0.66}
\newcommand{\LkRtwoSubMain}{0.19}
\newcommand{\LkCovRtwoCyc}{0.37}
\newcommand{\LkCovRtwoSdCyc}{0.04}
\newcommand{\LkCovRtwoSub}{\textminus{}0.17}
\newcommand{\LkCovRtwoSdSub}{0.18}
\newcommand{\HrADiff}{\textminus{}1.39}
\newcommand{\HrALo}{\textminus{}2.16}
\newcommand{\HrAHi}{\textminus{}0.62}
\newcommand{\HrBDiff}{\textminus{}1.27}
\newcommand{\HrBLo}{\textminus{}2.03}
\newcommand{\HrBHi}{\textminus{}0.49}
\newcommand{\HrCorr}{\textminus{}0.08}
\newcommand{\RbOneDiff}{\textminus{}1.63}
\newcommand{\RbOneLo}{\textminus{}2.20}
\newcommand{\RbOneHi}{\textminus{}1.03}
\newcommand{\RbFiveADiff}{\textminus{}0.40}

\newcommand{\RbFiveBDiff}{+0.06}

\newcommand{\RbFiveCDiff}{\textminus{}0.05}

\newcommand{\RbBestLo}{\textminus{}0.44}

\newcommand{\RbRtwoPpgOne}{0.54}
\newcommand{\MomTplAloneDiff}{\textminus{}0.70}
\newcommand{\MomTplAloneLo}{\textminus{}1.28}
\newcommand{\MomTplAloneHi}{\textminus{}0.17}

\newcommand{\PpgsTplAloneDiff}{+0.82}
\newcommand{\PpgsTplAloneLo}{+0.03}
\newcommand{\PpgsTplAloneHi}{+1.62}
\newcommand{\SeedAMin}{\textminus{}1.12}
\newcommand{\SeedAMax}{\textminus{}0.55}
\newcommand{\SeedBMin}{\textminus{}1.22}
\newcommand{\SeedBMax}{+0.15}
\newcommand{\SeedBsecMin}{+0.31}
\newcommand{\SeedBsecMax}{+0.64}
\newcommand{\RfMomDiff}{\textminus{}0.85}
\newcommand{\RfMomLo}{\textminus{}1.54}
\newcommand{\RfMomHi}{\textminus{}0.22}
\newcommand{\RfManDiff}{+0.14}
\newcommand{\RfManLo}{\textminus{}0.29}
\newcommand{\RfManHi}{+0.53}
\newcommand{\RfChrDiff}{+0.11}
\newcommand{\RfChrLo}{\textminus{}0.58}
\newcommand{\RfChrHi}{+0.79}
\newcommand{\RfPpgpDiff}{+0.39}
\newcommand{\RfPpgpLo}{\textminus{}0.24}
\newcommand{\RfPpgpHi}{+0.99}

\newcommand{\MaeRndManC}{7.37}

\begin{document}

\title{Does the Pulse Know Your Age? A Subject-Level, Covariate-Controlled Re-analysis of a Public TCM Pulse-Diagnosis Dataset
}

\author{\IEEEauthorblockN{Chi-Sheng Chen\IEEEauthorrefmark{1},
Yi-Wei Liao\IEEEauthorrefmark{2},
Kang-Lin Hsieh\IEEEauthorrefmark{2},
Wei-An Hou\IEEEauthorrefmark{3} and
Sheng-Chieh Huang\IEEEauthorrefmark{4}\textsuperscript{,}\IEEEauthorrefmark{5}}
\IEEEauthorblockA{\IEEEauthorrefmark{1}Brain Research Center, National Tsing Hua University, Hsinchu, Taiwan\\
Email: m50816m50816@gmail.com}
\IEEEauthorblockA{\IEEEauthorrefmark{2}National Center for High-Performance Computing, National Institutes of Applied Research, Hsinchu, Taiwan\\
Email: 2603026@niar.org.tw, 2503142@niar.org.tw}
\IEEEauthorblockA{\IEEEauthorrefmark{3}Independent Researcher\\
Email: weian0309@gmail.com}
\IEEEauthorblockA{\IEEEauthorrefmark{4}Institute of Electrical and Computer Engineering, National Yang Ming Chiao Tung University, Hsinchu, Taiwan}
\IEEEauthorblockA{\IEEEauthorrefmark{5}School of Chinese Medicine, College of Medicine, National Yang Ming Chiao Tung University, Taipei, Taiwan\\
Email: shengchiehhuang@nycu.edu.tw}
}

\maketitle

\begin{abstract}
Digital pulse-diagnosis devices record the radial pressure pulse that a practitioner of traditional Chinese medicine (TCM) palpates at the wrist. A public dataset of such recordings was proposed for vascular-age estimation, and a later study reported a coefficient of determination of 0.93 on it. We re-analysed the \NMain{} usable people of the \NAll-subject release with subject-level cross-validation, a baseline of cuff blood pressure, body-mass index and sex, and frozen encoders with a linear read-out. Adding a mean-beat template to the baseline reduced the mean absolute error of age from \MaeCov{} to \MaeTplC{} years (paired difference \CADiff{}, 95\% CI \CALo{} to \CAHi{}), and the gain held with heart rate in the baseline. With the dataset authors' pipeline, splitting pulse cycles instead of people raised $R^2$ from \LkRtwoSub{} to \LkRtwoCyc{}, and blood pressure and sex alone reached $R^2=\LkCovRtwoCyc$ under cycle splits. With the covariates included, no foundation model was distinguishable from the mean beat, and the photoplethysmography (PPG) model PaPaGei did not beat the same network with random weights; in post hoc comparisons with their own random weights, MOMENT was the only public model that gained from pretraining. In an exploratory experiment added after these results, one small, untuned pretraining run on invasive arterial pressure beat random weights but not the same run on PPG. We also document inconsistencies in the release, including a stated sampling rate that does not fit the records and a waveform shared by two subjects with different labels.

\textit{Clinical relevance}---In this dataset a 10-s wrist pressure recording lowered the error of age prediction by about \CAAbs{} years beyond cuff blood pressure, body-mass index, sex and heart rate; claims of much higher accuracy should be checked for the same person appearing in training and test data.
\end{abstract}

\begin{figure*}[t]
\centering\includegraphics[width=\textwidth]{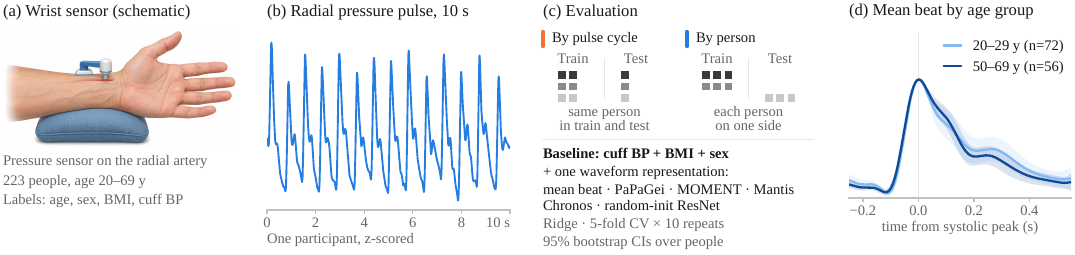}
\caption{Data and evaluation. (a) Schematic of wrist pressure sensing (AI-generated illustration, not the recording device; see Acknowledgment). (b) The record of one participant (time axis at the inferred 200~Hz). (c) Splitting by pulse cycle puts cycles of the same person in both training and test sets; splitting by person keeps each person on one side. Each waveform representation is added to a covariate-only baseline and read out by ridge regression. (d) Mean beat of the youngest and oldest age groups; shading shows $\pm$SD. Data from \cite{tang2025data} (CC~BY~4.0).}\label{fig:overview}
\end{figure*}

\section{Introduction}
Pulse diagnosis is a core examination in traditional Chinese medicine (TCM), but its reliability is poorly supported, and agreement depends on how precisely the pulse qualities are defined \cite{reliab2016review}. Sensor-based devices aim to make it quantitative by recording the radial pressure waveform at the wrist \cite{review2015tcmtech,review2022wrist}, but a lack of datasets and benchmarks has limited computational pulse diagnosis \cite{review2022wrist}. Arterial stiffening with age changes the shape of the peripheral pulse \cite{charlton2019pwdb}, which makes age, and the derived notion of vascular age, a natural first target for such devices \cite{bikia2021vascage}.

Tang \emph{et al.} released single-channel recordings from a TCM pulse-diagnosis device for \NAll{} people with age, sex, body-mass index (BMI) and cuff blood pressure (BP) \cite{tang2025scidata,tang2025data}. Their paper reports a random 70/30 split, and their released code splits pulse cycles, not people. A later study on the same people reported $R^2=0.93$ for men under pulse-cycle-level validation and ranked pulse pressure and mean arterial pressure, both from the cuff, as the most important features \cite{icce2026stacking}. On 452 people from a larger release by the same group \cite{ding2025pulsedb}, a deep model with \emph{in silico} pretraining and BP conditioning reached a mean absolute error (MAE) of 7.14 years with subject-level folds, after an age-bias correction fitted on each test fold \cite{han2026fphys}. Two questions remain open. First, all of these models receive cuff BP, so it is unclear how much the waveform itself contributes; Han \emph{et al.} note that their analysis cannot fully separate BP from waveform morphology \cite{han2026fphys}. Second, when cycles from one person appear in both training and test sets, a model can recognise the person instead of learning about age \cite{saeb2017usecase}. A third question is whether foundation models help: PaPaGei was pretrained on photoplethysmography (PPG) \cite{pillai2025papagei}, and Chronos \cite{ansari2024chronos}, MOMENT \cite{goswami2024moment} and Mantis \cite{feofanov2025mantis} on broad corpora in which pressure pulses are rare.

We make four contributions: (i) an audit of the public release; (ii) a subject-level estimate of what the pulse adds beyond BP, BMI and sex; (iii) a measurement of how much cycle-level splitting inflates accuracy; (iv) a comparison of frozen foundation models with a mean-beat template and randomly initialised networks, with an exploratory pretraining experiment on arterial pressure. Fig.~\ref{fig:overview} outlines the data and the evaluation.

\vspace{0pt plus 4\baselineskip}
\section{Methods}
\subsection{Data and audit}
We used the CC~BY~4.0 data \cite{tang2025data} described in \cite{tang2025scidata}: one wrist pressure recording per person from three hospitals affiliated with Hunan University of Chinese Medicine, made with a pressure-sensor pulse-diagnosis device. The release does not state the pulse position (cun, guan or chi) or the hold-down pressure. The paper gives the sampling rate as 1000~Hz and the recording length as about 30~s, but each record has 2001 samples and a median beat period of \AuPeriod{} samples, which at 1000~Hz would mean 2~s at \AuHrK{}~bpm. At 200~Hz a record spans 10~s at a median \AuHrTwo{}~bpm; we used 200~Hz. The processed file holds \NCycles{} cycles, as the paper's abstract states, whereas its data description gives 2,365. Two subjects (0015797, 0015798) share an identical waveform but have different labels, and one subject (0016661) has different labels in the raw and processed files; all three were excluded, leaving \NMain{} people (sensitivity analysis with all \NAll{} below). The original collection was exempted from ethics review (Anqing Normal University, AQNU2025038) \cite{tang2025scidata}; we used only these de-identified public data. Before writing our analysis protocol we ran a pilot on the larger release \cite{ding2025pulsedb}, which contains these people, so the directions of C1 and C3 below were known in advance. That release states no licence on its data page and was not used for any reported result.

\subsection{Representations}
Records were band-pass filtered (0.5--12~Hz, fourth-order Chebyshev~II, zero phase, as for PaPaGei) and z-scored. The \emph{mean beat} averages beats aligned on systolic peaks (detected with a minimum distance of 0.33~s and prominence of 0.5~SD), from 0.25~s before to 0.55~s after each peak, each min--max normalised and resampled to 128 points, plus its first difference and heart rate (256 features). We also used the 15 handcrafted cycle features of the dataset authors, averaged per person. For the foundation models the record was resampled to 125~Hz (1250 samples, the input length of PaPaGei). We extracted frozen embeddings from PaPaGei-S and PaPaGei-P \cite{pillai2025papagei} (\DimRes{} dimensions, the exported layer), from the PaPaGei-S network with random weights (three seeds), and from Chronos-Bolt-base (\DimChr), MOMENT-1-large (\DimMom) and Mantis-8M (\DimMan), which saw three 512-sample crops whose embeddings were averaged.

\subsection{Evaluation}
The target was chronological age. We used subject-level five-fold cross-validation stratified by age quintile, repeated ten times, with a standardised ridge read-out whose penalty was chosen inside each training fold. Each representation was evaluated alone and concatenated with the covariates (systolic and diastolic BP, BMI, sex). We report MAE and $R^2$ of the pooled out-of-fold predictions, averaged over repeats, without age-bias correction. For paired comparisons, each person's absolute error was averaged over repeats and the difference between two methods was bootstrapped over people (2000 resamples); these intervals are conditional on the fitted models. The decision rules were written after the pilot and before the main analysis: the waveform adds information if the upper 95\% bound of the difference between mean beat plus covariates and covariates alone is below zero (C1); PaPaGei-S transfers if, with the covariates, it beats random weights and beats the mean beat by at least 0.3 years, both with upper bounds below zero (C2).

\emph{Split analysis (C3).} We reran the authors' released pipeline (their features plus systolic BP and sex, random forest with 100 trees and depth 25) with 20 cycle-level and 20 subject-level 70/30 splits, scoring test cycles.

\emph{Control (C4), added after C2.} Intended as a positive control, we drew \PdbN{} surgical patients from PulseDB \cite{wang2023pulsedb}, derived from VitalDB \cite{lee2022vitaldb} (IRB H-1408-101-605, consent waived), took one 10-s window per person with simultaneous finger PPG and radial arterial pressure (ABP), and applied the same pipeline to both signals, with BP from the arterial line.

\emph{Exploratory pressure pretraining (C5), added after C1--C4 and specified before training.} We pretrained the PaPaGei-P ResNet (\NParamM{}M parameters) with an NT-Xent loss \cite{chen2020simclr} in which two windows of the same patient form a positive pair, as in PaPaGei-P, once on invasive ABP and once on PPG from the same \PtN{} PulseDB patients (\PtWin{} windows, at most \PtPer{} per patient, disjoint from C4; \PtTrain{} for training, \PtHeld{} held out to monitor it). Each run used \PtSteps{} steps of \PtBatch{} patients, random \PtCropS-s crops with amplitude scaling and noise, and three seeds, without tuning. The pooled features after the final ReLU were specified as the primary embedding and the output of the linear layer on which the loss was computed, the layer PaPaGei exports, as secondary; seeds were averaged. Pressure pretraining had to beat the same network with random weights (C5a) and pretrained on PPG (C5b), each with an upper bound below zero, and to beat the mean beat by at least 0.5 years with an upper bound below zero (C5c).

\begin{figure}[t]
\centering\includegraphics[width=\columnwidth]{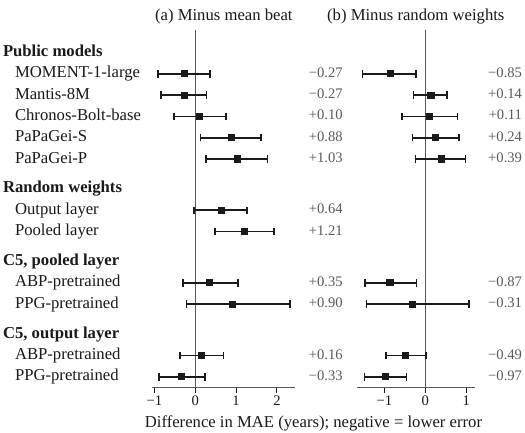}
\caption{Neural-network encoders, each read out with BP, BMI and sex (\NMain{} people). (a) Encoder minus the mean beat. (b) Encoder minus the same architecture with random weights at the same layer: C2a for PaPaGei-S and C5a for the C5 networks; the other rows were added after all results (three random seeds each). Squares: paired difference in MAE; bars: 95\% bootstrap intervals over people; numbers: point estimates; both panels share one scale. Public models and the random-weight output layer use each model's exported embedding, for PaPaGei the final linear layer, where random weights give the same embedding for both PaPaGei architectures; the pooled layer before it is the primary embedding for C5. C5: the PaPaGei-P ResNet pretrained here on PulseDB arterial pressure (ABP) or finger PPG.}\label{fig:forest}
\end{figure}

\emph{Sensitivity analyses, added after all results.} After an internal review we added heart rate to the covariates and removed it from the mean beat; a robust read-out (covariates fitted by least squares and not penalised, ridge on the residual, features non-zero in fewer than 5\% of training people dropped, predictions clipped to the training age range); the C3 pipeline with BP and sex only; and, for Fig.~\ref{fig:forest}b, random-weight versions of MOMENT, Mantis and Chronos-Bolt built from their released configurations with each architecture's own initialisation (three seeds).

\begin{figure}[t]
\centering\includegraphics[width=\columnwidth]{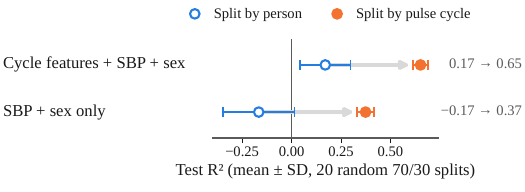}
\caption{The dataset authors' random forest (\NAll{} people) under 20 random 70/30 splits by person and by pulse cycle, with its 15 cycle features plus systolic BP and sex, and with systolic BP and sex only. Points: mean test $R^2$; bars: $\pm$1 SD over splits.}\label{fig:split}
\end{figure}

\section{Results}
\subsection{The pulse adds information beyond the covariates}
Covariates alone gave an MAE of \MaeCov{} years ($R^2=\RtwoCov$); the median age of the training fold gave \MaeMedian{} years. Adding the mean beat lowered the MAE to \MaeTplC{} years ($R^2=\RtwoTplC$), a paired difference of \CADiff{} years (95\% CI \CALo{} to \CAHi{}); C1 holds (Table~\ref{tab:main}). Heart rate was unrelated to age ($r=$~\HrCorr). With heart rate in the baseline the gain was \HrADiff{} years (\HrALo{} to \HrAHi{}), without the heart-rate feature \HrBDiff{} (\HrBLo{} to \HrBHi{}), and under the robust read-out \RbOneDiff{} (\RbOneLo{} to \RbOneHi{}). The handcrafted features added \HcCovDiff{} years (\HcCovLo{} to \HcCovHi{}), but one person with extreme ratio features had an average error of \HcWorst{} years. Including all \NAll{} people changed the pre-specified differences by at most \SensPre{} years and any other difference in Table~\ref{tab:main} by at most \SensAll. For systolic BP, no waveform representation beat age, BMI and sex alone (MAE \MaeSbpCov{} mmHg; mean beat \SbpTplDiff{}, CI \SbpTplLo{} to \SbpTplHi{}), as expected for an amplitude-normalised waveform.

\begin{table}[t]
\caption{Age prediction, \NMain{} people, subject-level cross-validation (MAE in years and $R^2$, means over 10 repeats)}\label{tab:main}
\centering\small\setlength{\tabcolsep}{3.5pt}
\begin{tabular}{lcccc}
\toprule
& \multicolumn{2}{c}{Waveform alone} & \multicolumn{2}{c}{+ BP, BMI, sex} \\
Representation & MAE & $R^2$ & MAE & $R^2$ \\
\midrule
Training-fold median & \MaeMedian & \RtwoMedian & -- & -- \\
BP, BMI, sex only & -- & -- & \MaeCov & \RtwoCov \\
Mean beat & \MaeTpl & \RtwoTpl & \MaeTplC & \RtwoTplC \\
Handcrafted \cite{tang2025scidata} & \MaeHc & \RtwoHc & \MaeHcC & \RtwoHcC \\
MOMENT-1-large & \MaeMom & \RtwoMom & \MaeMomC & \RtwoMomC \\
Mantis-8M & \MaeMan & \RtwoMan & \MaeManC & \RtwoManC \\
Chronos-Bolt-base & \MaeChr & \RtwoChr & \MaeChrC & \RtwoChrC \\
Random-init ResNet & \MaeRnd & \RtwoRnd & \MaeRndC & \RtwoRndC \\
PaPaGei-S & \MaePpgs & \RtwoPpgs & \MaePpgsC & \RtwoPpgsC \\
PaPaGei-P & \MaePpgp & \RtwoPpgp & \MaePpgpC & \RtwoPpgpC \\
\midrule
\multicolumn{5}{l}{\emph{C5, pooled layer (primary)}} \\
Random init & \MaeFiveRndPAlone & \RtwoFiveRndPAlone & \MaeFiveRndP & \RtwoFiveRndP \\
PPG-pretrained$^\dagger$ & \MaeFivePpgPreAlone & \RtwoFivePpgPreAlone & \MaeFivePpgPre & \RtwoFivePpgPre \\
ABP-pretrained & \MaeFiveAbpAlone & \RtwoFiveAbpAlone & \MaeFiveAbp & \RtwoFiveAbp \\
\multicolumn{5}{l}{\emph{C5, output layer (secondary)}} \\
PPG-pretrained & \MaeFivePpgPreOutAlone & \RtwoFivePpgPreOutAlone & \MaeFivePpgPreOut & \RtwoFivePpgPreOut \\
ABP-pretrained & \MaeFiveAbpOutAlone & \RtwoFiveAbpOutAlone & \MaeFiveAbpOut & \RtwoFiveAbpOut \\
\bottomrule
\end{tabular}\\[2pt]
\parbox{\columnwidth}{\footnotesize C5 rows also average three seeds. The output layer is the embedding used for PaPaGei above; at that layer random weights give the Random-init ResNet row. $^\dagger$See Section~\ref{sec:fm} for the negative $R^2$.}
\end{table}

\subsection{Cycle-level splits inflate accuracy}
With cycle-level splits, \LkShared\% of test cycles came from people who also appeared in training, and the authors' pipeline reached MAE \LkMaeCyc{} years and $R^2=\LkRtwoCyc\pm\LkRtwoSdCyc$ (their own split: $R^2=\LkAuthRtwo$). With subject-level splits it gave MAE \LkMaeSub{} years and $R^2=\LkRtwoSub\pm\LkRtwoSdSub$ (with \NMain{} people, \LkRtwoCycMain{} and \LkRtwoSubMain). Systolic BP and sex alone, which are constant within a person, reached $R^2=\LkCovRtwoCyc\pm\LkCovRtwoSdCyc$ under cycle-level splits and \LkCovRtwoSub$\pm$\LkCovRtwoSdSub{} under subject-level splits (Fig.~\ref{fig:split}): cycle splitting lets a model recognise people without any waveform.

\subsection{Foundation models and pretraining}\label{sec:fm}
With the covariates, no encoder was distinguishable from the mean beat (Fig.~\ref{fig:forest}a); MOMENT and Mantis differed from it by \MomTplDiff{} and \ManTplDiff{} years (CIs \MomTplLo{} to \MomTplHi{} and \ManTplLo{} to \ManTplHi{}). PaPaGei-S did not beat random weights (\CBaDiff{}, CI \CBaLo{} to \CBaHi{}; Fig.~\ref{fig:forest}b) and was worse than the mean beat (\CBbDiff{}, CI \CBbLo{} to \CBbHi{}), as was PaPaGei-P (\PpgpTplDiff{}, CI \PpgpTplLo{} to \PpgpTplHi{}); C2 fails. Against their own random weights (post hoc), pretraining helped MOMENT (\RfMomDiff{}, CI \RfMomLo{} to \RfMomHi{}) but not Mantis (\RfManDiff{}, CI \RfManLo{} to \RfManHi{}), Chronos-Bolt (\RfChrDiff{}, CI \RfChrLo{} to \RfChrHi{}) or PaPaGei-P (\RfPpgpDiff{}, CI \RfPpgpLo{} to \RfPpgpHi{}); Mantis with random weights reached an MAE of \MaeRndManC{} years. Without the covariates MOMENT beat the mean beat (\MomTplAloneDiff{}, CI \MomTplAloneLo{} to \MomTplAloneHi{}) and PaPaGei-S did not (\PpgsTplAloneDiff{}, CI \PpgsTplAloneLo{} to \PpgsTplAloneHi{}), so part of what the general models capture overlaps with the covariates. Under the robust read-out every decision was unchanged and no encoder's lower bound relative to the mean beat fell below \RbBestLo{} years. PaPaGei-S changed little with the assumed sampling rate (MAE \MaeFslC{} and \MaeFshC{} at 150 and 250~Hz, \MaePpgsC{} at 200~Hz). On the PulseDB control PaPaGei-S did not beat random weights on PPG either (\PdbPpgDiff{}, CI \PdbPpgLo{} to \PdbPpgHi{}), but there the covariates gave $R^2=\PdbRtwoCov$ and the mean beat added nothing (PPG \PdbTplPpgDiff{}, CI \PdbTplPpgLo{} to \PdbTplPpgHi{}), so this sample had too little age signal to serve as a positive control. On 906 PulseDB patients, frozen PPG-model embeddings did predict age \cite{brag2026ppgage}.

Pressure pretraining beat the same ResNet with random weights (Fig.~\ref{fig:forest}b; \FiveADiff{}, CI \FiveALo{} to \FiveAHi{}; C5a holds; seeds \SeedAMin{} to \SeedAMax) but not the same ResNet pretrained on PPG (\FiveBDiff{}, CI \FiveBLo{} to \FiveBHi{}; C5b fails; seeds \SeedBMin{} to \SeedBMax) or the mean beat (\FiveCDiff{}, CI \FiveCLo{} to \FiveCHi{}; C5c fails). The negative $R^2$ of the PPG-pretrained network coincided with pooled channels that were non-zero in at most five people, on which single people received errors of up to \DiagWorst{} years (post hoc). The robust read-out, which drops such channels, gave it $R^2=\RbRtwoPpgOne$ and left C5a--c unchanged (\RbFiveADiff, \RbFiveBDiff{} and \RbFiveCDiff{} years). At the exported layer, pressure pretraining was worse than PPG pretraining (\FiveBsecDiff{}, CI \FiveBsecLo{} to \FiveBsecHi{}; seeds \SeedBsecMin{} to \SeedBsecMax) and not clearly better than random weights (\FiveAsecDiff{}, CI \FiveAsecLo{} to \FiveAsecHi{}). The PPG-pretrained network at that layer had the lowest MAE in Table~\ref{tab:main}, \MaeFivePpgPreOut{} years, though not clearly below the mean beat (\FivePpgTplSecDiff{}, CI \FivePpgTplSecLo{} to \FivePpgTplSecHi{}).

\emph{Age-bias correction.} The rescaling $(\hat y-b)/a$ common in age prediction \cite{delange2020brainage} raised the MAE of each of the three models we tested by \BcWorseMin{}--\BcWorseMax{} years; fitting it on the test fold's own ages, as in \cite{han2026fphys}, is optimistically biased.

\section{Discussion}
The wrist pulse recorded by a TCM device carries age information that BP, BMI, sex and heart rate do not, about \CAAbs{} years of MAE in this young cohort, leaving an MAE of \MaeTplC{} years; whether the residual reflects vascular ageing would need an external reference such as pulse wave velocity. Reported accuracies far above this level on the same data coincide with cycle-level splitting, under which BP and sex alone reach $R^2=\LkCovRtwoCyc$. Once the covariates were included, frozen foundation models with a linear read-out were not distinguishable from a 256-feature mean beat, only MOMENT clearly gained from its pretraining over random weights, and one small pretraining run on invasive arterial pressure, which differs from a wrist contact sensor, was no better than the same run on PPG. On these data the evaluation design changed the conclusions more than the choice among the representations we tried.

\emph{Limitations.} The release has one channel of unknown position and hold-down pressure, a sampling rate that we inferred, 10~s per person, a young population (median \AgeMedian{} years, range \AgeMin--\AgeMax) from one province, no site label and no medical history. Encoders were frozen with a linear read-out, fine-tuning was not tried, and our pretraining was one small, untuned run. The decision rules followed a pilot on the larger release, and the control, the pretraining experiment and the sensitivity analyses were added after the main result. Pulse-type labels, which TCM practice relies on, are not available, so pulse-type recognition could not be studied.

\section{Conclusion}
On a public TCM pulse dataset, the wrist pulse lowers the error of age prediction by about \CAAbs{} years beyond BP, BMI, sex and heart rate, and neither public foundation models nor an exploratory network pretrained on arterial pressure was clearly better than a mean-beat template. Evaluations of pulse-diagnosis models should split by person, report a covariate-only baseline, and audit the data before modelling. Code and the protocol with its dated amendments: \url{https://github.com/ChiShengChen/tcm-pulse-age}.


\bibliographystyle{IEEEtran}
\bibliography{refs}

@article{tang2025scidata,
  author = {Tang, Qingfeng and Ding, Pengcheng and Dai, Guowei and Zhang, Liangliang and Wang, Guangjun and Su, Benyue and Hu, Xiaojuan and Cui, Ji and Qu, Haoyu and An, Hui},
  title = {{A short recorded pulse dataset for vascular age prediction in China}},
  year = {2025},
  doi = {10.1038/s41597-025-05598-1},
  journal = {Scientific Data},
  volume = {12},
  number = {1},
  pages = {1274}
}

@article{han2026fphys,
  author = {Han, Incheol and Choi, Soo Hyun and Kang, Donghun and Hwang, Ho Bin and Shin, Jeong-Hun and Lee, Jongshill and Kim, In Young},
  title = {{Vascular age estimation from radial pressure waveforms using multi-task deep learning with in silico model-based pretraining}},
  year = {2026},
  doi = {10.3389/fphys.2026.1949336},
  journal = {Frontiers in Physiology},
  volume = {17},
  pages = {1949336}
}

@inproceedings{icce2026stacking,
  author = {Tran, Kim Phuong and Nguyen, Tuan Duy and Ngoc, Ha My Nguyen and Nguyen, Phuong and Nguyen, Viet Dung},
  title = {{Cardiovascular Risk Assessment Based on Vascular Age Gap Using Stacking Ensemble Learning}},
  year = {2026},
  doi = {10.1109/icce70609.2026.11658458},
  booktitle = {2026 Eleventh International Conference on Communications and Electronics (ICCE)},
  pages = {301--306}
}

@article{review2022wrist,
  author = {Guo, Chaoxun and Jiang, Zhixing and He, Haoze and Liao, Yining and Zhang, David},
  title = {{Wrist pulse signal acquisition and analysis for disease diagnosis: A review}},
  year = {2022},
  doi = {10.1016/j.compbiomed.2022.105312},
  journal = {Computers in Biology and Medicine},
  volume = {143},
  pages = {105312}
}

@article{review2015tcmtech,
  author = {Velik, Rosemarie},
  title = {{An objective review of the technological developments for radial pulse diagnosis in Traditional Chinese Medicine}},
  year = {2015},
  doi = {10.1016/j.eujim.2015.06.006},
  journal = {European Journal of Integrative Medicine},
  volume = {7},
  number = {4},
  pages = {321--331}
}

@article{reliab2016review,
  author = {Bilton, Karen and Zaslawski, Chris},
  title = {{Reliability of Manual Pulse Diagnosis Methods in Traditional East Asian Medicine: A Systematic Narrative Literature Review}},
  year = {2016},
  doi = {10.1089/acm.2016.0056},
  journal = {The Journal of Alternative and Complementary Medicine},
  volume = {22},
  number = {8},
  pages = {599--609}
}

@article{bikia2021vascage,
  author = {Bikia, Vasiliki and Fong, Terence and Climie, Rachel E and Bruno, Rosa-Maria and Hametner, Bernhard and Mayer, Christopher and Terentes-Printzios, Dimitrios and Charlton, Peter H},
  title = {{Leveraging the potential of machine learning for assessing vascular ageing: state-of-the-art and future research}},
  year = {2021},
  doi = {10.1093/ehjdh/ztab089},
  journal = {European Heart Journal - Digital Health},
  volume = {2},
  number = {4},
  pages = {676--690}
}

@article{wang2023pulsedb,
  author = {Wang, Weinan and Mohseni, Pedram and Kilgore, Kevin L. and Najafizadeh, Laleh},
  title = {{PulseDB: A large, cleaned dataset based on MIMIC-III and VitalDB for benchmarking cuff-less blood pressure estimation methods}},
  year = {2023},
  doi = {10.3389/fdgth.2022.1090854},
  journal = {Frontiers in Digital Health},
  volume = {4},
  pages = {1090854}
}

@article{lee2022vitaldb,
  author = {Lee, Hyung-Chul and Park, Yoonsang and Yoon, Soo Bin and Yang, Seong Mi and Park, Dongnyeok and Jung, Chul-Woo},
  title = {{VitalDB, a high-fidelity multi-parameter vital signs database in surgical patients}},
  year = {2022},
  doi = {10.1038/s41597-022-01411-5},
  journal = {Scientific Data},
  volume = {9},
  number = {1},
  pages = {279}
}

@article{saeb2017usecase,
  author = {Saeb, Sohrab and Lonini, Luca and Jayaraman, Arun and Mohr, David C. and Kording, Konrad P.},
  title = {{The need to approximate the use-case in clinical machine learning}},
  year = {2017},
  doi = {10.1093/gigascience/gix019},
  journal = {GigaScience},
  volume = {6},
  number = {5},
  pages = {gix019}
}

@article{delange2020brainage,
  author = {de Lange, Ann-Marie G. and Cole, James H.},
  title = {{Commentary: Correction procedures in brain-age prediction}},
  year = {2020},
  doi = {10.1016/j.nicl.2020.102229},
  journal = {NeuroImage: Clinical},
  volume = {26},
  pages = {102229}
}

@article{charlton2019pwdb,
  author = {Charlton, Peter H. and Mariscal Harana, Jorge and Vennin, Samuel and Li, Ye and Chowienczyk, Phil and Alastruey, Jordi},
  title = {{Modeling arterial pulse waves in healthy aging: a database for in silico evaluation of hemodynamics and pulse wave indexes}},
  year = {2019},
  doi = {10.1152/ajpheart.00218.2019},
  journal = {American Journal of Physiology-Heart and Circulatory Physiology},
  volume = {317},
  number = {5},
  pages = {H1062--H1085}
}

@inproceedings{pillai2025papagei,
  author = {Arvind Pillai and Dimitris Spathis and Fahim Kawsar and Mohammad Malekzadeh},
  title = {{PaPaGei: Open Foundation Models for Optical Physiological Signals}},
  year = {2025},
  booktitle = {International Conference on Learning Representations (ICLR)}
}

@inproceedings{goswami2024moment,
  author = {Mononito Goswami and Konrad Szafer and Arjun Choudhry and Yifu Cai and Shuo Li and Artur Dubrawski},
  title = {{MOMENT: A Family of Open Time-series Foundation Models}},
  year = {2024},
  booktitle = {International Conference on Machine Learning (ICML)},
  series = {Proceedings of Machine Learning Research},
  volume = {235},
  pages = {16115--16152}
}

@article{ansari2024chronos,
  author = {Abdul Fatir Ansari and Lorenzo Stella and Caner Turkmen and Xiyuan Zhang and Pedro Mercado and Huibin Shen and Oleksandr Shchur and Syama Sundar Rangapuram and Sebastian Pineda Arango and Shubham Kapoor and Jasper Zschiegner and Danielle C. Maddix and Hao Wang and Michael W. Mahoney and Kari Torkkola and Andrew Gordon Wilson and Michael Bohlke-Schneider and Yuyang Wang},
  title = {{Chronos: Learning the Language of Time Series}},
  year = {2024},
  journal = {Transactions on Machine Learning Research},
  url = {https://openreview.net/forum?id=gerNCVqqtR}
}

@inproceedings{feofanov2025mantis,
  author = {Vasilii Feofanov and Songkang Wen and Shifeng Xie and Simon Roschmann and Marius Alonso and Hongbo Guo and Romain Ilbert and Malik Tiomoko and Quentin Bouniot and Zeynep Akata and Lujia Pan and Jianfeng Zhang and Ievgen Redko},
  title = {{Mantis: Lightweight Foundation Model for Time Series Classification}},
  year = {2026},
  booktitle = {International Conference on Machine Learning (ICML)},
  series = {Proceedings of Machine Learning Research},
  volume = {306},
  pages = {30692--30719}
}

@inproceedings{chen2020simclr,
  author = {Ting Chen and Simon Kornblith and Mohammad Norouzi and Geoffrey Hinton},
  title = {{A Simple Framework for Contrastive Learning of Visual Representations}},
  year = {2020},
  booktitle = {International Conference on Machine Learning (ICML)},
  series = {Proceedings of Machine Learning Research},
  volume = {119},
  pages = {1597--1607}
}

@misc{tang2025data,
  author = {Tang, Qingfen and Ding, Pengcheng and Dai, Guowei and Zhang, Liangliang and Wang, Guangjun and Su, Benyue and Hu, Xiaojuan and Cui, Ji and Qu, Haoyu and An, Hui},
  title = {{A short recorded pulse dataset for vascular age prediction in China}},
  year = {2025},
  howpublished = {figshare dataset, doi:10.6084/m9.figshare.28287185.v1},
  doi = {10.6084/m9.figshare.28287185.v1}
}

@misc{ding2025pulsedb,
  author = {Ding, Pengcheng and Tang, Qingfen and Dai, Guowei and Zhang, Liangliang and Su, Benyue and Qu, Haoyu and An, Hui and Wang, Guangjun and Cui, Ji and Hu, Xiaojuan},
  title = {{Pulse wave database}},
  year = {2025},
  howpublished = {figshare dataset, doi:10.6084/m9.figshare.28239251.v1},
  doi = {10.6084/m9.figshare.28239251.v1}
}

@misc{brag2026ppgage,
  author = {Brag, N.},
  title = {{Benchmarking Open-Source PPG Foundation Models for Biological Age Prediction}},
  year = {2026},
  howpublished = {arXiv:2603.14030}
}
\end{document}